\documentclass[conference]{IEEEtran}
\IEEEoverridecommandlockouts
\usepackage{cite}
\usepackage{hyperref}
\usepackage{amsmath,amssymb,amsfonts}
\usepackage{algorithm}
\usepackage{algpseudocode}
\usepackage{graphicx}
\usepackage[caption=false,font=scriptsize,labelfont=sf,textfont=sf]{subfig}
\usepackage{booktabs}
\usepackage{textcomp}
\usepackage[table]{xcolor}
\usepackage{pgfplots}
\usepackage{url}
\usepackage{multirow}
\usepackage{comment}
\pgfplotsset{compat=1.18}

\newcommand{\std}[1]{\tiny$\pm$#1}
\colorlet{ours}{blue!10}

\pgfplotsset{
  colplot/.style={
    width=\columnwidth, height=4.6cm,
    scale only axis=false,
    xmin=-0.05, xmax=1.05, xtick={0,0.2,0.4,0.6,0.8,1.0},
    xticklabel style={/pgf/number format/fixed, /pgf/number format/precision=1},
    xlabel={Communication reliability $q$},
    label style={font=\footnotesize}, tick label style={font=\footnotesize},
    legend style={font=\scriptsize, draw=none, fill=white, fill opacity=0.85, text opacity=1,
                  legend columns=3, /tikz/every even column/.append style={column sep=4pt}},
    grid=major, grid style={dashed,gray!30},
    every axis plot/.append style={thick, mark size=1.8pt},
  },
}

\def\BibTeX{{\rm B\kern-.05em{\sc i\kern-.025em b}\kern-.08em
    T\kern-.1667em\lower.7ex\hbox{E}\kern-.125emX}}

\begin{document}

\title{LLM Reasoning within Hierarchical Task Planning for UAV Teams under Unreliable Communication}

\author{
    \IEEEauthorblockN{Jonah McFadden\IEEEauthorrefmark{1}, Liangqi Yuan\IEEEauthorrefmark{1}, Stanislav Ponomarev\IEEEauthorrefmark{2}, Bishal Thapa\IEEEauthorrefmark{2}, and Christopher G. Brinton\IEEEauthorrefmark{1}\\
    \IEEEauthorrefmark{1}Purdue University, \IEEEauthorrefmark{2}RTX BBN Technologies \\
    Email: \{jdmcfadd, liangqiy, cgb\}@purdue.edu, \{stanislav.ponomarev, bishal.thapa\}@rtx.com}}

\maketitle

\begin{abstract}
Teams of unmanned aerial vehicles (UAVs) often operate in conditions with unreliable communication and semantic information that is difficult to automatically incorporate into a conventional task planner.  
Existing task planners typically assume complete knowledge of the mission or reliable communication, whereas agents based on large language models (LLMs) plan unreliably and coordinate through verbose natural-language messages.
We propose Shared Planning and Reasoning for Teams Across Networks (SPARTAN), a decentralized framework that places LLM reasoning within the hierarchical task planning of each UAV. In SPARTAN, all UAVs use an identical task tree that decomposes the mission into tasks, and each UAV plans its actions from this tree. The LLM fills in the missing information in the tree by estimating the requirements of each task from the operator's brief before launch, and during the mission execution, its fine-tuned version estimates what tasks silent teammates are currently working on (which tasks are "covered"). UAVs exchange messages encoded with a codebook derived from the same tree instead of natural language.
We evaluate SPARTAN in simulated missions with ten UAVs, long communication outages, and tasks that need one, two, or three UAVs. When each UAV is in contact 20--40\% of the time, SPARTAN reduces the mean mission duration by 8.6\% compared to a hierarchical task planner (HTP) and by 36.1\% compared to an LLM agent. The codebook also reduces the mean message size by 92.9\% compared to the LLM agent, from 594 to 42 bits.
\end{abstract}

\section{Introduction}
\label{sec:intro}

There is increasing interest in deploying teams of UAVs in missions such as search and rescue, surveillance, and disaster response, where the communication links between them are disconnected, disrupted, intermittent, and limited (DDIL) and much of the context is known only from an operator's natural-language briefing~\cite{darpa_baa}. Each UAV must therefore choose its next task with incomplete knowledge of (i) the requirements of each task (e.g., the number of UAVs it needs), and (ii) the current state of its teammates, which it learns only from their messages. Intermittent links also confine communication to brief windows, so messages between UAVs must be compact.

\textbf{Relevant Literature.} Hierarchical planners can create mission-centric courses of action with certainty, as long as the tasks are well-defined in a domain-specific language~\cite{darpa_ack}. Task planners produce efficient plans for UAV teams but assume complete knowledge of the mission~\cite{nau2003shop2} and continuous sharing of plans among teammates~\cite{choi2009cbba}. Methods designed for limited communication relax the latter assumption by scheduling communication among UAVs~\cite{zhang2026cocoplan,amigoni2017exploration} or by coordinating with fewer messages~\cite{sao2025edcbba}, yet their inability to process a natural-language brief leads to incomplete knowledge. In contrast, LLM-based agents can create plans from natural-language instructions~\cite{kannan2024smartllm,chen2024scalable,zhang2024coela,yuan2026next} and coordinate UAV swarms through natural-language messages~\cite{rally2025}. However, LLMs plan unreliably~\cite{valmeekam2023planbench}, multi-agent LLM systems frequently fail through misalignment between agents~\cite{cemri2025mast,yuan2026theory}, and their messages are long~\cite{yuan2026large}. Existing hybrid methods let an LLM translate a problem for a classical planner~\cite{liu2023llmp} or propose task decompositions inside an HTN planner~\cite{munozavila2025chathtn}, but they do not use the LLM to adjust for missing information, and the integration of LLMs with hierarchical planning remains largely unexplored~\cite{puertamerino2025roadmap}.

\textbf{Problem Statement.} Existing task planners keep every action within the constraints but cannot reason about missing information, whereas LLM agents can reason, but plan unreliably and communicate through verbose messages. Thus, there is need for both LLM reasoning to account for missing information, and planners to keep plans constrained and reliable. Motivated by this, we aim to answer the following key question:
\vspace{-1mm}
\begin{quote}
\textbf{\textit{In UAV teams with unreliable communication, how should LLM reasoning inform the task planning of each UAV to complete the mission faster, while keeping every action within the constraints and communication compact?}}
\vspace{-1mm}
\end{quote}

\textbf{Overview.} To answer this question, we propose SPARTAN, in which the collaborative task planner of each UAV makes every decision and an LLM only fills in the blanks of a task tree shared by the team, such as the requirements of a task or the coverage of a task by silent teammates. The planner admits only actions that satisfy the constraints, each answer of the LLM is restricted to the values that the task tree allows, and the LLM is queried only when it has evidence (such as teammate messages or observations) to draw inferences from and its answer could change the next action. UAVs exchange messages encoded with a codebook derived from the same tree, and these messages fill the same blanks with exact knowledge whenever communication is feasible. Messages and LLM reasoning can thus serve as interchangeable sources of knowledge as communication reliability varies.

\textbf{Contributions.} The main contributions of this paper are summarized as follows:
\begin{itemize}
    \item We propose SPARTAN, a decentralized framework in which all UAVs share a task tree as the common interface for planning, reasoning, and communication. The tree defines the actions of the task planner, the questions for the LLM, and the codebook of the messages.
    \item We develop a decision process in which LLM reasoning takes the place of lost messages. At each decision, the task planner identifies the missing information on which its next action depends, and queries the LLM only when no recent message provides it. We fine-tune the LLM on simulated missions to estimate the tasks covered by silent teammates.
    \item We evaluate SPARTAN against an HTP and an LLM agent at communication reliabilities from 0 to 1 in simulated missions. At reliabilities of 0.2 and 0.4, SPARTAN completes missions in 8.6\% less time than the HTP and 36.1\% less than the LLM agent. The codebook reduces the mean message size by 92.9\% compared to the LLM agent. We also evaluate pre-planning and execution separately, and each stage shortens missions on its own.
\end{itemize}

\section{Methodology}
\label{sec:method}

\subsection{Problem Formulation}
Let $\mathcal{N} = \{1, \dots, N\}$ denote a team of UAVs that executes a mission over discrete time steps $k = 0, 1, \dots$, and let $s_i(k)$ denote the state of UAV $i$ at step $k$ (e.g., its position). The mission consists of a set of tasks $\mathcal{S}$ at known sites, and each task $j \in \mathcal{S}$ has an attribute $\omega_j$ that is unknown at the time of launch (e.g., whether the task requires one UAV, two UAVs at the same time, or visits from several UAVs). At each step, UAV $i$ takes an action $a_i(k)$, such as flying toward a site, working on a task, or returning to the ground station. The constraints $\mathcal{C}$ restrict the actions available in each state (e.g., the battery must cover the return flight), and we denote by $\mathcal{A}_{\mathcal{C}}(s)$ the set of actions that satisfy $\mathcal{C}$ in state $s$. The UAVs coordinate by exchanging messages of at most $B$ bits. Each UAV is in contact for a fraction $q \in [0, 1]$ of the time, which we call the communication reliability, and a message reaches a teammate only if both are in contact. The information $\mathcal{I}_i(k)$ of UAV $i$ at step $k$ thus consists of the mission brief $b$ from the operator, its own observations, and the messages that have reached it, and each UAV acts through a decentralized policy $a_i(k) = \mu_i\big(\mathcal{I}_i(k)\big)$.

Let $T$ denote the mission duration, the first step at which all tasks are complete. The team seeks policies that minimize the expected mission duration while satisfying the constraints,
\begin{equation}
\begin{aligned}
    \min_{\{\mu_i\}_{i \in \mathcal{N}}} \quad & \mathbb{E}\left[ T \right] \\
    \text{s.t.} \quad & \mu_i\big(\mathcal{I}_i(k)\big) \in \mathcal{A}_{\mathcal{C}}\big(s_i(k)\big), \quad \forall i \in \mathcal{N}, \ \forall k,
\end{aligned}
\label{eq:objective}
\end{equation}
where the expectation is taken over the attributes of the tasks and the delivery of messages. The main challenge of Problem~\eqref{eq:objective} is that each UAV must act on incomplete information. Its best action depends on the attribute $\omega_j$ of each task, on whether the task is already complete, and on the current task of each teammate, but $\mathcal{I}_i(k)$ contains these quantities only in part, and lower communication reliability leaves more of them unknown or uncertain.

\begin{algorithm}[t]
\caption{Decision Loop of UAV $i$ during the Mission}
\label{alg:reason}
\textbf{Input}: Task tree $\mathcal{T}$ with blanks $\mathcal{X} = \mathcal{X}_{\mathrm{env}} \cup \mathcal{X}_{\mathrm{team}}$ and domains $\mathcal{D}$, constraints $\mathcal{C}$, mission brief $b$, LLM $f_{\theta}$, fine-tuned LLM $f_{\theta'}$, cutoff $\tau$ \\
\textbf{Output}: Actions of UAV $i$ that satisfy $\mathcal{C}$
\begin{algorithmic}[1]
\Statex \begin{center}\texttt{/* Start of Mission*/}\end{center}
\For{each blank $x \in \mathcal{X}_{\mathrm{env}}$}
    \State $\beta(x) \gets f_{\theta}(b, x)$, constrained to $\mathcal{D}(x)$
\EndFor

\Statex \begin{center}\texttt{/* During Mission*/}\end{center}
\While{the mission is not complete}
    \State Wait until an action ends or a message arrives
    \For{each received message $(x, v)$}
        \State $\beta(x) \gets v$ \Comment{messages replace beliefs}
    \EndFor
    \For{each blank $x \in \mathcal{X}_{\mathrm{team}}$ without a recent message, at most six per decision}
        \If{there is no evidence about $x$}
            \State $\beta(x) \gets$ default split
        \ElsIf{the first action of $\textsc{Plan}(\mathcal{T}, \mathcal{C}, \beta)$ differs across the values $v \in \mathcal{D}(x)$ of $x$}
            \State $\beta(x) \gets \mathbf{1}\big[f_{\theta'}(\text{yes} \mid \beta, x) \geq \tau\big]$
        \EndIf
    \EndFor
    \State $\pi \gets \textsc{Plan}(\mathcal{T}, \mathcal{C}, \beta)$
    \State Execute the first action $a$ of $\pi$
    \If{$a$ claims a task or yields a finding $(x, v)$}
        \State Send $(x, v)$, known completions to teammates
    \EndIf
\EndWhile
\end{algorithmic}
\end{algorithm}

\subsection{System Architecture}
\label{sec:overview}
\begin{figure}[t]
    \centering
    \includegraphics[width=1.0\linewidth]{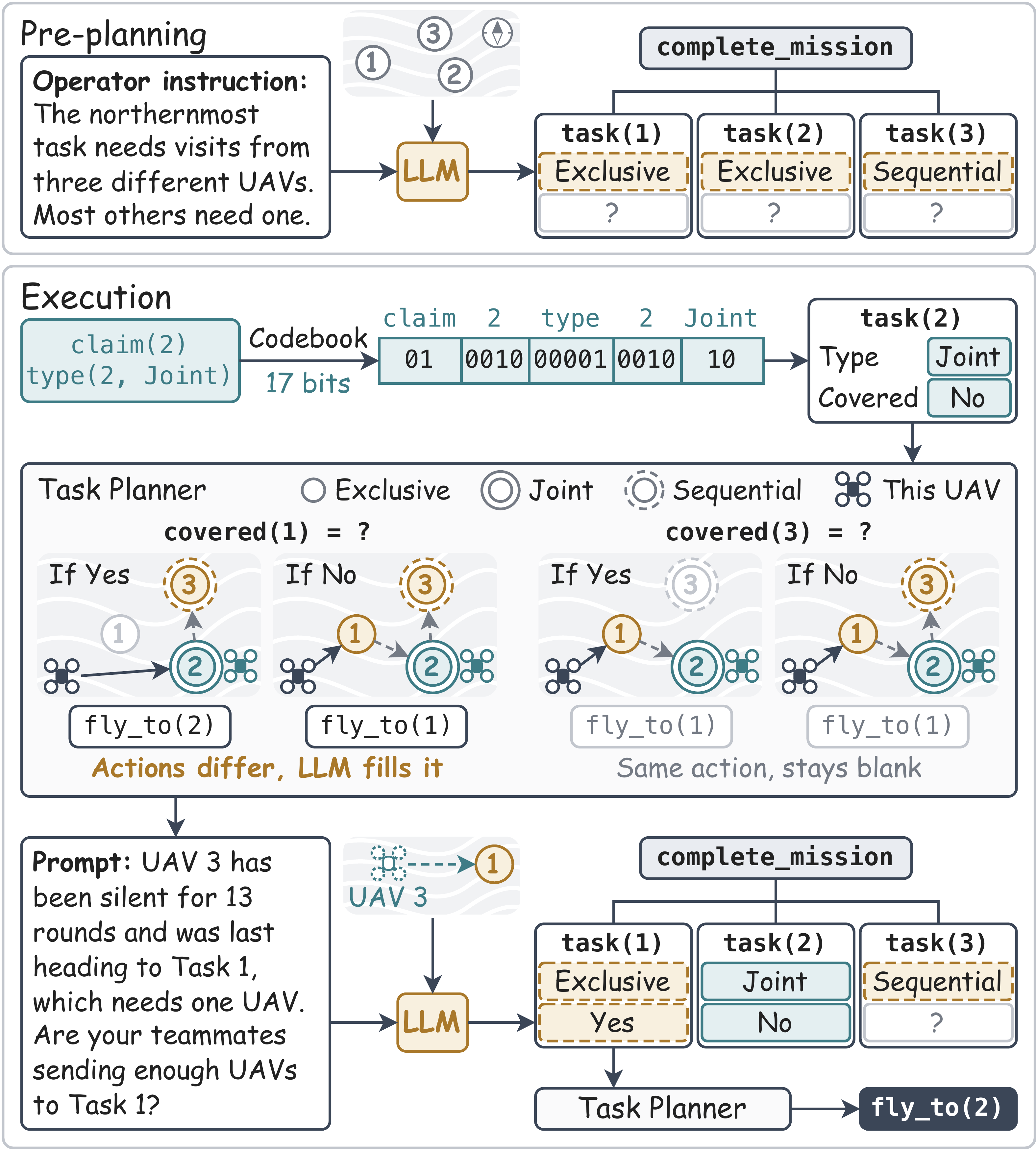}
    \vspace{-6mm}
    \caption{Overview of SPARTAN on each UAV. \textit{Top:} Before launch, the LLM converts the operator instruction into the type of each task. \textit{Bottom:} During the mission, messages and the LLM fill the remaining blanks, and the task planner selects every action from the filled tree.}
    \vspace{-4mm}
    \label{fig:system}
\end{figure}

Fig.~\ref{fig:system} and Algorithm~\ref{alg:reason} summarize the architecture and the decision process of each UAV in SPARTAN, which consists of a task planner, an LLM, and a communication module that interact through the blanks of a shared task tree. In our implementation, each decision controls where the UAV flies. Each unknown quantity of Problem~\eqref{eq:objective} is a blank $x$ of the tree that takes a value from a finite set $\mathcal{D}(x)$ (e.g., one to three UAVs for the attribute of a task). We denote by $\mathcal{X}_{\mathrm{env}}$ the blanks for the attributes of tasks and by $\mathcal{X}_{\mathrm{team}}$ the blanks for the coverage of each task, i.e., whether it is complete or has enough teammates on it, and each UAV keeps an estimate $\beta(x) \in \mathcal{D}(x)$, called a belief, for every blank. The task planner selects every action from the actions that satisfy the constraints given these beliefs (Section~\ref{sec:HTP}), so a UAV always keeps enough battery to return At launch, the LLM forms beliefs about the attributes of tasks from the brief, and during the mission, it forms beliefs only about the coverage blanks for which it has evidence and whose values could change the next action, and these beliefs yield to messages and observations according to their source and age (Section~\ref{sec:reasoning}). Whenever a UAV claims a task or makes an observation, it sends a message to reachable teammates, which contains the claimed task, the observations, and the tasks known to be complete, each represented by its index in a codebook derived from the tree, so a message occupies only a few bytes.

\subsection{Hierarchical Task Planning}
\label{sec:HTP}
\begin{figure}[t]
    \centering
    \includegraphics[width=\linewidth]{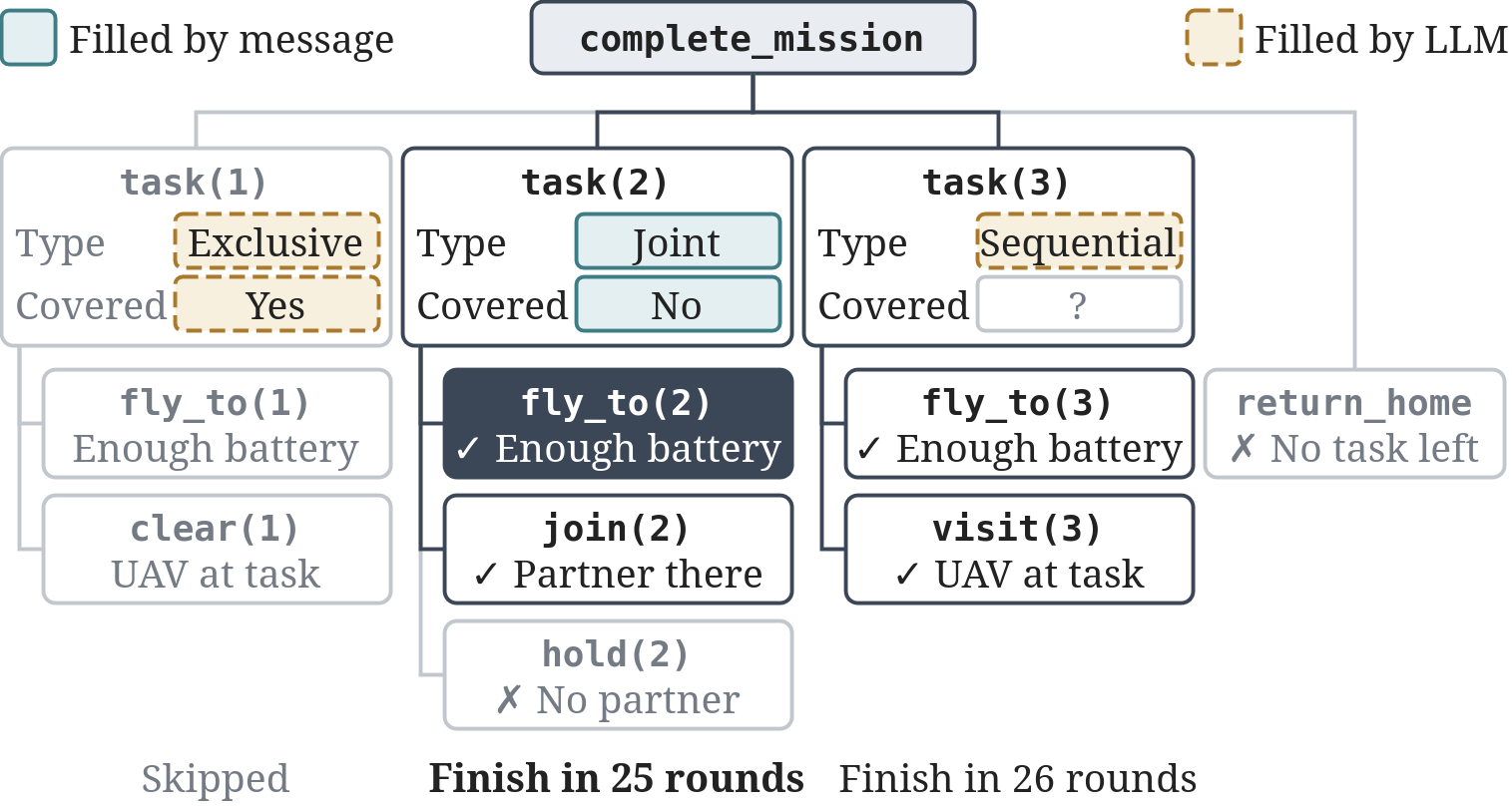}
    \vspace{-6mm}
    \caption{Decision making of the task planner on the filled task tree in Fig.~\ref{fig:system}. The task planner compares the branches by their finishing time and executes only the dark action before it decides again.}
    \vspace{-4mm}
    \label{fig:tasktree}
\end{figure}

Fig.~\ref{fig:tasktree} shows an example task tree of the missions in this paper, which domain experts construct once for each type of mission and reuse across missions of that type. The root task of completing the mission decomposes into one task for each open site and a final return to the ground station. Each site task decomposes into flying to the site and an action that depends on the type of the task. The blanks determine how tasks are decomposed, as the belief about the type of a task determines the required action, and the belief regarding teammate intent allow division-of-labor. Each action carries preconditions that encode the constraints, and the planner admits an action only if its preconditions hold in the state left by the preceding actions. Among the admissible decompositions, the planner finds the one that completes the remaining tasks in the least time through a depth-first branch-and-bound search, and the UAV executes the first action of the resulting plan.

\begin{figure*}[t]
\centering
\scriptsize
\begin{minipage}[t]{0.48\textwidth}
\textbf{(a) Pre-planning}
\begin{verbatim}
OPERATOR'S BRIEF:
Okay, a few notes on where you're headed. Don't go to the
river crossings alone: meet a partner there and do it
together. One look at the medical sites won't convince me;
I want three different drones to go past each of them,
whenever it suits. The other places are simple, any one of
you can handle them. I'm working from old notes, so expect
the odd exception.

SITES:
  Site 0: covered bridge
  Site 1: walk-in clinic
  ...
  Site 12: vineyard

How many drones does each site need?
\end{verbatim}
\end{minipage}\hfill
\begin{minipage}[t]{0.48\textwidth}
\textbf{(b) Execution}
\begin{verbatim}
Round 84 of the mission. The target needs 3 drones, and 2
that you can hear are on the way.
It has no deadline.
It is 10 rounds of flight from the base and 10 from you.
Silent teammates (5):
- Teammate 4: last heard 78 rounds ago, going to THIS
  target.
- Teammate 1: last heard 33 rounds ago, going to THIS
  target.
- Teammate 9: last heard 76 rounds ago, going to another
  target that is complete now; from there it needed 16
  rounds to get here, so it has had 60 rounds to spare; 4
  other open targets were nearer to it.
  ...
Other targets not known to be complete: 5. Known to be
complete: 7.
\end{verbatim}
\end{minipage}
% From test mission seed 626277; (b) is a query about Site 1 at q = 0.4
\caption{User prompts of the LLM in SPARTAN, from one test mission. Ellipses mark omitted text. In (b), the system prompt asks whether the target is taken care of without this UAV, to be answered with yes or no.}
\vspace{-4mm}
\label{fig:prompts}
\end{figure*}

\subsection{LLM Reasoning and Belief Update}
\label{sec:reasoning}
\textbf{LLM Reasoning.} The LLM running on each UAV plays two roles in SPARTAN, each filling one kind of blank in the task tree. \textit{(i) Pre-planning.} Before launch, the LLM converts the brief into estimates of the blanks in $\mathcal{X}_{\mathrm{env}}$, the attributes of the tasks (Fig.~\ref{fig:prompts}a), so the first plan of every UAV is already based on the brief. \textit{(ii) Execution.} During the mission, a fine-tuned LLM takes the place of lost messages by estimating the blanks in $\mathcal{X}_{\mathrm{team}}$. It answers coverage questions, each of which asks for a yes or no on the coverage of one task, given time and distance facts about each silent teammate (Fig.~\ref{fig:prompts}b). The task is believed covered only if the probability of ``yes'' is at least $\tau = 90\%$, so a UAV leaves a task to its teammates only with high confidence. These estimates determine the tasks that remain unresolved and thus the division of labor within the team. The planner asks a coverage question only when the answer could change its first action and there is evidence about the silent teammates, such as an earlier message from one of them (Algorithm~\ref{alg:reason}). Without such evidence, the UAVs follow a default split that divides the open tasks by their direction from the base.

\textbf{Fine-Tuning for Execution.} Pre-planning needs common knowledge (e.g., recognizing a walk-in clinic as a medical site) and takes place before launch, so the original LLM has time to reason over the brief site by site. Execution instead depends on the behavior of teammates, such as the time they spend on a task and their choice of the next one, and each decision must be made during flight. We therefore train the LLM offline with supervised fine-tuning (SFT) to answer the coverage questions directly with a single word. Each training example pairs a coverage question from a simulated mission, in the format of Fig.~\ref{fig:prompts}b, with the correct answer (yes or no) obtained from the actual state of the simulation. We train a LoRA adapter~\cite{hu2022lora} of rank 16 on 40,000 such examples with the cross-entropy loss on the answer, while the weights of the base LLM stay frozen. The examples come from 48 mission settings, whose team sizes, work durations, outage lengths, $q$, map sizes, and task counts all differ from our tests, so the LLM learns the general behavior of teammates across missions. The checkpoint and the cutoff $\tau$ are selected on 12 further settings. Each UAV thus stores one base LLM for both stages and loads the small adapter only during execution.

\textbf{Belief Update.} Messages, observations, and the LLM can all fill the same blank, so each UAV combines them according to their reliability and recency. \textit{(i) Source.} Recent messages and the UAV's own observations take precedence over LLM answers, so an incorrect estimate of the LLM lasts only until a teammate reports or the UAV observes the true value. \textit{(ii) Age.} A message loses its precedence once it is no longer recent, and every belief about a teammate expires after a fixed time, since a silent teammate may have completed or abandoned its task. The expired blank is then estimated again by the LLM if it still affects the next action. Consequently, the beliefs of a UAV about its teammates come mostly from messages when links are reliable and increasingly from the LLM as links degrade, provided that the LLM has a non-zero amount of information to infer from.

\section{Experiment and Results}
\label{sec:exp}
\subsection{Experiment Setup}

\textbf{Mission Setup.} In each simulated mission, ten UAVs take off from a common base, complete a set of tasks at sites placed randomly in a 2.5\,km square centered on the base, and return. Each mission has 6 to 12 \emph{Exclusive} tasks, which one UAV completes alone once it has been at the location for 20 rounds, 1 to 4 \emph{Joint} tasks, which need two UAVs on site for 20 rounds, and 2 to 4 \emph{Sequential} tasks, which need 20 rounds from three UAVs each. A UAV learns the type of a task only when it reaches the site or when a teammate reports it, and learns that a task is complete by completing it or from a teammate. The brief describes in plain words which kinds of places need more than one UAV (e.g., ``Don't go to the river crossings alone''), and 10 to 20\% of the sites are exceptions to it. The simulation advances in rounds, in each of which every UAV may replan and then moves up to 100\,m. A UAV can move up to 10\,km before needing to return to the common base and recharge. Otherwise, that UAV will be unusable for the rest of the mission. One in three tasks have a deadline between 90 and 180 rounds; missed deadlines and lost UAVs are recorded in Table~\ref{tab:violations_q}. A mission fails if it is not finished within 500 rounds, and its length is then recorded as 500. Each UAV switches between being in and out of contact (a two-state Gilbert--Elliott channel) with a mean outage of 20 rounds. A UAV out of contact neither sends nor receives, and lost messages are not resent. We vary the share of time in contact, $q$, from 0 to 1, so a pair of UAVs is linked about $q^2$ of the time. The scenario parameters are set on development missions that are separate from the test missions.

\textbf{Baselines.} We compare SPARTAN with two baselines that represent the two classes of existing approaches, namely task planners and LLM agents. The \textbf{HTP} follows hierarchical task planning in the style of SHOP2~\cite{nau2003shop2} and coordinates the team by exchanging claims of tasks, a common mechanism in decentralized task allocation~\cite{choi2009cbba}. It plans from structured information only, namely the task types observed and the claims of teammates, and treats every task of unknown type as requiring a single UAV. The \textbf{LLM Agent} follows ReAct~\cite{yao2023react}, as in recent LLM-based multi-robot planners~\cite{kannan2024smartllm,chen2024scalable}. At each decision, it reasons over the brief, the positions of the sites, and the latest message of each teammate, chooses its own action, and writes a natural-language message to its teammates.

\textbf{Implementation.} Both LLM-based methods use NVIDIA Nemotron-3.5-Lightning-30B-A3B with its thinking mode disabled, served through vLLM on four NVIDIA H100s with a 30\,s timeout. In pre-planning and in the LLM agent, the original LLM runs at a temperature of 0.2. Each reply contains a free-text field in which the LLM reasons before giving its answer, and structured-output decoding confines the answer to the values that the schema allows. In execution, the fine-tuned LLM runs at a temperature of 0 and answers each coverage question with a single word, and the probability of ``yes'' is computed from its output token probabilities. SPARTAN tests at most six blanks per decision, and its beliefs about teammates expire after 10 rounds. The task planner and SPARTAN share the same task tree and message codebook. UAV message limit is set to 100 characters (800 bits for non-natural language messages). Every method runs on the same 100 missions at each level of communication reliability, and we report means with 95\% confidence intervals. The code and experiment configurations are available at \url{https://github.com/mcfadden-byte/SPARTAN-Simulation}.

% Consider cutting the schema example for space
\begin{comment}
\begin{figure}[t]
\centering
\scriptsize
\begin{verbatim}
SPARTAN (one property per question asked):
{"type": "object",
 "properties": {
   "reason":  {"type": "string", "maxLength": 300},
   "answers": {"type": "object",
     "properties": {
       "type_4":  {"enum": ["1","2","3","unknown"]},
       "cover_9": {"enum": ["yes","no","unknown"]}},
     "required": ["type_4","cover_9"],
     "additionalProperties": false}},
 "required": ["reason","answers"],
 "additionalProperties": false}

LLM agent:
{"type": "object",
 "properties": {
   "thought": {"type": "string", "maxLength": 300},
   "action":  {"enum": ["IDLE","RECALL","FLY 0", ...]},
   "message": {"type": "string", "maxLength": 100}},
 "required": ["thought","action","message"],
 "additionalProperties": false}
\end{verbatim}
\caption{Reply schemas, enforced by the inference server through constrained decoding. Answer and action fields are typed as strings restricted to the listed values.}
\label{fig:schemas}
\end{figure}
\end{comment}

\subsection{Results}

\begin{table*}[t]
\centering
\caption{Mean mission duration $T$ (rounds) and mean message size $b$ (bits) with 95\% confidence intervals, at each communication reliability $q$ and averaged over all $q$. Failed missions count as 500 rounds. Bold marks the best mean of the three methods.}
\vspace{-4mm}
\label{tab:main}
\setlength{\tabcolsep}{5pt}
\begin{tabular}{llrrrrrrr}
\toprule
Method & & $q=0.0$ & $q=0.2$ & $q=0.4$ & $q=0.6$ & $q=0.8$ & $q=1.0$ & Average \\
\midrule
\multirow{2}{*}{HTP} & $T$ & $\mathbf{281.6}$ \std{15.8} & $194.2$ \std{11.1} & $155.1$ \std{10.0} & $137.3$ \std{9.1} & $129.1$ \std{8.1} & $\mathbf{112.3}$ \std{8.0} & $168.3$ \std{8.7} \\
 & $b$ & $\mathbf{36.0}$ \std{1.4} & $\mathbf{39.1}$ \std{1.6} & $42.8$ \std{1.7} & $44.3$ \std{1.8} & $45.2$ \std{1.7} & $45.2$ \std{1.7} & $42.1$ \std{1.6} \\
\midrule
\multirow{2}{*}{LLM agent} & $T$ & $397.0$ \std{18.7} & $274.3$ \std{14.4} & $224.9$ \std{11.5} & $203.0$ \std{11.4} & $182.2$ \std{11.6} & $175.6$ \std{11.6} & $242.8$ \std{11.0} \\
 & $b$ & $588.1$ \std{11.3} & $584.3$ \std{11.2} & $587.7$ \std{9.7} & $595.2$ \std{9.4} & $597.1$ \std{9.2} & $614.2$ \std{8.6} & $594.4$ \std{7.9} \\
\midrule
\rowcolor{ours}  & $T$ & $283.8$ \std{18.5} & $\mathbf{176.1}$ \std{12.1} & $\mathbf{142.9}$ \std{9.3} & $\mathbf{128.7}$ \std{7.2} & $\mathbf{118.1}$ \std{6.9} & $113.4$ \std{7.0} & $\mathbf{160.5}$ \std{8.8} \\
\rowcolor{ours} \multirow{-2}{*}{SPARTAN (ours)} & $b$ & $37.4$ \std{1.5} & $39.5$ \std{1.7} & $\mathbf{42.0}$ \std{1.7} & $\mathbf{43.6}$ \std{1.7} & $\mathbf{44.5}$ \std{1.7} & $\mathbf{45.1}$ \std{1.7} & $\mathbf{42.0}$ \std{1.6} \\
\midrule
\quad Pre-planning only & $T$ & $283.1$ \std{19.3} & $181.0$ \std{13.3} & $153.6$ \std{10.3} & $136.8$ \std{9.0} & $127.4$ \std{7.9} & $112.7$ \std{6.9} & $165.8$ \std{9.6} \\
\quad Execution only & $T$ & $281.6$ \std{15.8} & $177.9$ \std{10.6} & $143.0$ \std{8.2} & $127.5$ \std{7.3} & $117.5$ \std{6.6} & $112.3$ \std{8.0} & $160.0$ \std{8.0} \\
\quad Without fine-tuning & $T$ & $280.7$ \std{18.5} & $222.9$ \std{16.4} & $172.0$ \std{12.1} & $156.9$ \std{10.1} & $152.1$ \std{10.1} & $114.1$ \std{7.1} & $183.1$ \std{10.4} \\
\bottomrule
\end{tabular}
\vspace{-5mm}
\end{table*}

\begin{table*}[t]
\centering
\caption{Constraint violations and LLM errors per mission with 95\% confidence intervals, at each communication reliability $q$ and averaged over all $q$ (all 100 missions per cell): $B$, UAVs lost to an empty battery; $D$, missed task deadlines; $L$, LLM errors (timeouts, malformed replies); Total, $B+D+L$. Bold marks the lowest value for each metric and $q$.}
\vspace{-2mm}
\label{tab:violations_q}
\setlength{\tabcolsep}{5pt}
\begin{tabular}{llrrrrrrr}
\toprule
Method & & $q=0.0$ & $q=0.2$ & $q=0.4$ & $q=0.6$ & $q=0.8$ & $q=1.0$ & Average \\
\midrule
\multirow{4}{*}{HTP} & $B$ & $\mathbf{0.00}$ \std{0.00} & $\mathbf{0.00}$ \std{0.00} & $\mathbf{0.00}$ \std{0.00} & $\mathbf{0.00}$ \std{0.00} & $\mathbf{0.00}$ \std{0.00} & $\mathbf{0.00}$ \std{0.00} & $\mathbf{0.00}$ \std{0.00} \\
 & $D$ & $0.35$ \std{0.11} & $0.15$ \std{0.08} & $0.05$ \std{0.04} & $0.07$ \std{0.05} & $0.06$ \std{0.06} & $\mathbf{0.00}$ \std{0.00} & $0.11$ \std{0.04} \\
 & $L$ & $\mathbf{0.00}$ \std{0.00} & $\mathbf{0.00}$ \std{0.00} & $\mathbf{0.00}$ \std{0.00} & $\mathbf{0.00}$ \std{0.00} & $\mathbf{0.00}$ \std{0.00} & $\mathbf{0.00}$ \std{0.00} & $\mathbf{0.00}$ \std{0.00} \\
 & Total & $0.35$ \std{0.11} & $0.15$ \std{0.08} & $\mathbf{0.05}$ \std{0.04} & $0.07$ \std{0.05} & $0.06$ \std{0.06} & $\mathbf{0.00}$ \std{0.00} & $0.11$ \std{0.04} \\
\midrule
\multirow{4}{*}{LLM agent} & $B$ & $1.23$ \std{0.26} & $1.01$ \std{0.28} & $0.57$ \std{0.17} & $0.52$ \std{0.19} & $0.39$ \std{0.16} & $0.34$ \std{0.18} & $0.68$ \std{0.12} \\
 & $D$ & $2.06$ \std{0.24} & $1.66$ \std{0.24} & $1.42$ \std{0.23} & $0.96$ \std{0.19} & $0.85$ \std{0.21} & $0.73$ \std{0.18} & $1.28$ \std{0.17} \\
 & $L$ & $3.59$ \std{0.41} & $2.86$ \std{0.39} & $2.61$ \std{0.36} & $2.64$ \std{0.41} & $2.48$ \std{0.41} & $2.86$ \std{0.40} & $2.84$ \std{0.21} \\
 & Total & $6.88$ \std{0.60} & $5.53$ \std{0.64} & $4.60$ \std{0.54} & $4.12$ \std{0.58} & $3.72$ \std{0.60} & $3.93$ \std{0.62} & $4.80$ \std{0.41} \\
\midrule
\rowcolor{ours}  & $B$ & $\mathbf{0.00}$ \std{0.00} & $\mathbf{0.00}$ \std{0.00} & $\mathbf{0.00}$ \std{0.00} & $\mathbf{0.00}$ \std{0.00} & $\mathbf{0.00}$ \std{0.00} & $\mathbf{0.00}$ \std{0.00} & $\mathbf{0.00}$ \std{0.00} \\
\rowcolor{ours}  & $D$ & $\mathbf{0.18}$ \std{0.08} & $\mathbf{0.03}$ \std{0.03} & $\mathbf{0.04}$ \std{0.04} & $\mathbf{0.01}$ \std{0.02} & $\mathbf{0.00}$ \std{0.00} & $\mathbf{0.00}$ \std{0.00} & $\mathbf{0.04}$ \std{0.02} \\
\rowcolor{ours}  & $L$ & $0.02$ \std{0.03} & $0.08$ \std{0.06} & $0.06$ \std{0.06} & $0.03$ \std{0.03} & $0.01$ \std{0.02} & $0.01$ \std{0.02} & $0.03$ \std{0.02} \\
\rowcolor{ours} \multirow{-4}{*}{SPARTAN (ours)} & Total & $\mathbf{0.20}$ \std{0.08} & $\mathbf{0.11}$ \std{0.07} & $0.10$ \std{0.07} & $\mathbf{0.04}$ \std{0.04} & $\mathbf{0.01}$ \std{0.02} & $0.01$ \std{0.02} & $\mathbf{0.08}$ \std{0.03} \\
\bottomrule
\end{tabular}
\vspace{-2mm}
\end{table*}

\begin{table}[t]
\centering
\caption{Wall-clock computation per simulation round, averaged over all $q$. Missions ran in parallel on four GPUs.}
\vspace{-2mm}
\label{tab:time}
\small
\setlength{\tabcolsep}{3pt}
\begin{tabular}{lrrr}
\toprule
 & HTP & LLM agent & SPARTAN \\
\midrule
Time per round (s), mean     & 0.022 & 7.03 & 0.87 \\
Time per round (s), median   & 0.002 & 6.91 & 0.87 \\
LLM calls per round          & 0 & 1.58 & 0.57 \\
LLM calls per mission        & 0     & 384.2 & 81.2 \\
Latency per call (s)         & -- & 4.29 & 1.61 \\
Planning per decision (s)    & 0.014 & -- & 0.010 \\
\bottomrule
\end{tabular}
\end{table}

\begin{table}[t]
\centering
\caption{Accuracy (\%) of the coverage beliefs of SPARTAN at each $q$ with 95\% confidence intervals.}
\vspace{-2mm}
\label{tab:beliefs}
\setlength{\tabcolsep}{3pt}
\resizebox{\linewidth}{!}{
\begin{tabular}{lrrrrr}
\toprule
 & $q=0.2$ & $q=0.4$ & $q=0.6$ & $q=0.8$ & All \\
\midrule
Right when ``covered'' & $95.3$ \std{1.1} & $94.2$ \std{2.7} & $96.5$ \std{2.0} & $97.1$ \std{1.3} & $95.5$ \std{1.1} \\
Covered tasks recognized & $48.3$ \std{2.3} & $43.1$ \std{2.3} & $41.5$ \std{2.3} & $41.5$ \std{2.7} & $44.1$ \std{1.7} \\
All answers right & $60.8$ \std{1.8} & $63.0$ \std{1.7} & $67.7$ \std{1.5} & $72.2$ \std{1.5} & $65.5$ \std{1.0} \\
\bottomrule
\end{tabular}
}
\vspace{-2mm}
\end{table}

\begin{figure}[t]
\centering
\subfloat[LLM agent\label{fig:example1}]{
    \includegraphics[width=0.47\linewidth]{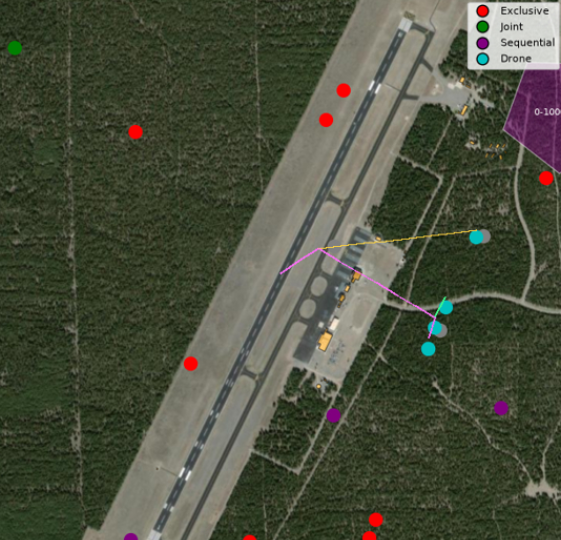}
}
\hfill
\subfloat[SPARTAN\label{fig:example2}]{
    \includegraphics[width=0.47\linewidth]{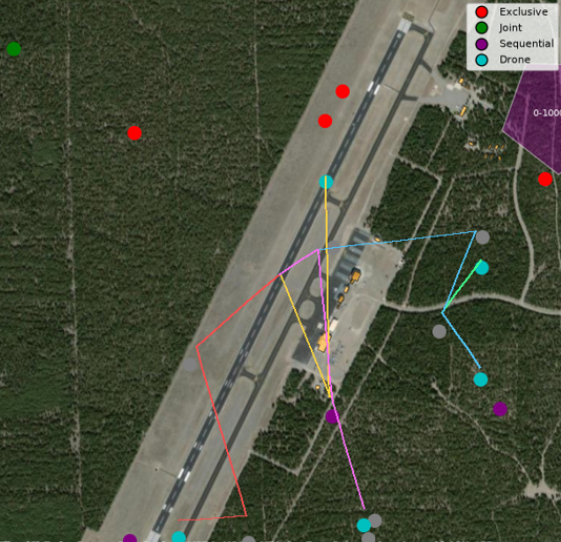}
}
\vspace{-2mm}
\caption{Division of labor in the same mission. (a) The UAVs of the LLM agent gather around the same site and repeat work, while (b) the UAVs of SPARTAN spread over the area and work on different tasks.}
\label{fig:examples}
\vspace{-4mm}
\end{figure}

\textbf{Performance Comparison.}
% Sentence 1 (pointer): the first word points to the table / figure.
Table~\ref{tab:main} compares the mission duration and message size of SPARTAN with those of the HTP and the LLM agent, where message size is averaged over all messages, including those lost in outages. Table~\ref{tab:time} reports their computation time. We highlight three key findings.

% Takeaway (i): a short emphasized claim about why the baselines fall short. what each baseline does and why that design cannot handle the setting.
\emph{(i) Existing approaches lack either information or reliable plans.} The HTP plans only from structured information, so under intermittent communication it repeats work that its silent teammates already cover. The LLM agent can reason about missing information, but plans unreliably, taking 43.1\% $\pm$ 4.7 longer than the HTP at $q=0.2$ and $0.4$ and at least 41\% longer at every $q$. In addition, it uses much more communication, since its messages are written in natural language. Fig.~\ref{fig:examples} shows one such mission, in which the UAVs of the LLM agent gather in one area while those of SPARTAN divide the tasks.

% Takeaway (ii): a short emphasized claim about SPARTAN. one sentence per metric, each tied to the part of SPARTAN responsible for it (task tree, LLM reasoning, or task-level messages).
\emph{(ii) SPARTAN combines LLM reasoning with efficient planning.} First, the generation of beliefs via an LLM shortens missions by 8.6\% $\pm$ 3.2 compared to the HTP at $q=0.2$ and $0.4$. Both stages shorten missions on their own, by 3.9\% $\pm$ 3.4 with pre-planning and 8.1\% $\pm$ 3.1 with execution. Execution brings the larger gain, since it takes the place of lost messages throughout the mission. Fine-tuning is the key to this gain, taking SPARTAN from 12.8\% $\pm$ 4.1 longer than the HTP to 8.6\% shorter. Second, its task tree structure allows it to send encoded messages rather than natural language, saving communication overhead compared to the LLM agent. Finally, the hierarchical task tree allows it to make better use of the data available, and know whether or not reasoning is needed (mean of 81.2 vs 384.2 LLM calls per mission).

% Takeaway (iii): a short emphasized claim about the setting where SPARTAN wins by the widest margin. Evidence for (iii): why this setting is special, then the finding with one grouped comparison such as (... vs.\ ...), then the mechanism behind it.
\emph{(iii) SPARTAN gains the most when communication is intermittent.} It finishes 6--9\% sooner than the HTP at each $q$ from 0.2 to 0.8, where the LLM infers the tasks of silent teammates from their earlier messages. It matches the HTP at the two extremes, where all messages arrive or none do. Missions take longer for every method as $q$ falls, since lost messages lead to repeated work.

\textbf{Communication Overhead.} Table~\ref{tab:main} shows that SPARTAN reduces the mean message size by more than 92\% at every $q$ compared to the LLM agent. The reduction comes from the shared task tree. The sender and the receiver hold the same tree, so a message carries only the codebook indices of the claimed task, the observations, and the completed tasks, while the LLM agent describes this information in words. The message size of SPARTAN increases slightly with $q$ (37.4 vs.\ 45.1 bits at $q=0$ and $q=1$), since a UAV that receives more messages also passes on more completed tasks.

\textbf{Constraint Violations.} Table~\ref{tab:violations_q} reports the lost UAVs, missed deadlines, and LLM errors per mission. SPARTAN and the HTP never lose a UAV, since the task planner admits an action only if the battery covers the return flight, whereas the LLM agent chooses its own actions and often runs out of battery before returning. SPARTAN also misses the fewest deadlines (0.04 vs.\ 0.11 for the HTP and 1.28 for the LLM agent), since it estimates the requirements of each task before launch and avoids repeated work during the mission. LLM errors are also rare in SPARTAN, since the planner queries the LLM less often and allows only valid answers

\textbf{Belief Accuracy.} Table~\ref{tab:beliefs} reports the accuracy of the coverage beliefs of SPARTAN. When SPARTAN believes that a task is covered, it is right 95.5\% of the time, compared to 68.7\% without fine-tuning. This difference explains the value of fine-tuning in Table~\ref{tab:main}, since a UAV that wrongly believes a task is covered leaves it undone and delays the whole mission. The accuracy stays above 94\% at every $q$ from 0.2 to 0.8, so the beliefs remain reliable even when most messages are lost. In pre-planning, the LLM reads 79.0\% of the task types correctly from the brief, compared to 61.8\% under the single-UAV assumption of the HTP, so the first plans already send enough UAVs to more of the Joint and Sequential tasks.

\section{Conclusion}
\label{sec:conclusion}
% Sentence 1 (problem and its difficulty): the question this work investigates and what makes it hard.
In this work, we investigate the collaboration of UAV teams under unreliable communication, in which each UAV must plan with incomplete knowledge of its tasks and teammates.
% Sentence 2 (finding on existing approaches): what the experiments reveal about the way existing approaches fail.
Experiments across communication reliabilities from 0 to 1 reveal that existing approaches lose mission time to repeated and poorly divided work.
% Sentence 3 (reason): what these approaches do that causes the failure, one clause for each class.
Task planners cannot reason about the missing information and repeat work that silent teammates already cover, whereas LLM agents can reason about it but plan unreliably and communicate through verbose messages.
% Sentence 4 (contrast): the mechanism of SPARTAN that the previous sentence lacks, and its result across all settings.
In contrast, SPARTAN uses LLM reasoning to fill in the missing information in a shared task tree and leaves every decision to the task planner, so it completes missions faster than both under intermittent communication while keeping messages compact.
% Sentence 6 (lesson): what the experiments indicate beyond this setting.
These results show that an LLM can estimate the behavior of silent teammates when it supplies information to a planner instead of making the decisions itself.

\bibliographystyle{IEEEtran}
\bibliography{reference}

\end{document}